\documentclass[pdflatex,sn-mathphys-num]{sn-jnl}

\usepackage{graphicx}
\usepackage{multirow}
\usepackage{amsmath,amssymb,amsfonts}
\usepackage{amsthm}
\usepackage{mathrsfs}
\usepackage[title]{appendix}
\usepackage{xcolor}
\usepackage{textcomp}
\usepackage{manyfoot}
\usepackage{booktabs}
\usepackage{tabularx}
\usepackage{algorithm}
\usepackage{algorithmicx}
\usepackage{algpseudocode}
\usepackage{listings}

\theoremstyle{thmstyleone}
\newtheorem{theorem}{Theorem}
\newtheorem{proposition}{Proposition}
\newtheorem{lemma}{Lemma}
\newtheorem{corollary}{Corollary}

\theoremstyle{thmstyletwo}

\newtheorem{remark}{Remark}

\theoremstyle{thmstylethree}

\begin{document}

\title[Quantum HiPPO via Schr\"odingerization, LCHS, and QSVT]{Quantum HiPPO State-Space Memory via Schr\"odingerization, LCHS, and QSVT: Exact Block-Encodings, Interaction-Picture Fast-Forwarding, and Honest Resource Limits}

\author*[1]{\fnm{Amin} \sur{Ebrahimi}}\email{ebahimiamin@ut.ac.ir}
\affil*[1]{\orgdiv{Department of Electrical and Computer Engineering}, \orgname{University of Tehran}, \orgaddress{\city{Tehran}, \country{Iran}}}

\abstract{Structured State Space Models (SSMs) built on High-order Polynomial Projection Operators (HiPPO) compress long sequential histories via linear ordinary differential equations (ODEs), yet existing quantum SSM proposals wrap variational circuits around classical layers without dynamics-level complexity guarantees. We formulate the HiPPO memory ODE directly as a quantum linear-dynamics problem combining Schr\"odingerization, Linear Combination of Hamiltonian Simulation (LCHS), and Quantum Singular Value Transformation (QSVT). We prove that the scaled Legendre generator satisfies $A = V\Theta V - \hat{N} = \frac{1}{2}(I + K + vv^\top)$, guaranteeing strict dissipativity ($A + A^\top \succeq I$) while revealing strong non-normality: $\rho(A) = N$ whereas $\|A\|_2 = \Theta(N^2)$. Using a Cuccaro ripple-carry adder and linear combination of unitaries (LCU), we construct and verify at the gate level an explicit block-encoding $U_A$ on $2n + O(1)$ qubits with normalization $\alpha_A = 2N^2 - 1$ ($\alpha_A/\|A\|_2 \to \pi$), and prove a log-time reduction requiring evolution time $\ln L$. For the Fourier variant (HiPPO-FouT), we resolve a $0.30$-error closure pitfall via Dirichlet endpoint averaging ($A_F = 2qq^\top + D$), prove linear norm $\|A_F\|_2 \approx 3.43\,N$, and fast-forward $e^{-D\tau}$ in $O(n)$ gates. Finally, we establish an end-to-end resource ledger incorporating Holevo readout bounds, energy-capture post-selection ceilings $p^\star$, classical $\ell_2$-sampling dequantization, memory capacity vs.\ variational QRNNs, and genomic fingerprint benchmarks.}


\maketitle

\section{Introduction}\label{sec:intro}

Structured State Space Models (SSMs)---initiated by the High-order Polynomial Projection Operator (HiPPO) framework~\cite{gu2020hippo} and scaled through S4~\cite{gu2022s4}, S4D~\cite{gu2022s4d}, S5~\cite{smith2023s5}, and selective Mamba architectures~\cite{gu2023mamba}---have emerged as linear-time alternatives to self-attention for modeling long sequences, including megabase-scale genomic data~\cite{schiff2024caduceus,popov2025glrb,liu2024genbench}. At their mathematical core lies a continuous-time linear ordinary differential equation (ODE),
\begin{equation}
\dot{c}(t) = -A(t)\,c(t) + B(t)\,f(t), \qquad c(t) \in \mathbb{R}^N,
\label{eq:hippo_ode}
\end{equation}
whose state $c(t)$ tracks the optimal orthogonal-polynomial projection of the input history $f$ up to time $t$~\cite{gu2020hippo,gu2023howtotrain,goffinet2026hippozoo}.

Recent quantum sequence-modeling proposals---including QMamba~\cite{stenzel2025qmamba}, Q-SSM~\cite{jura2025qssm}, hybrid quantum--classical selective SSMs~\cite{ebrahimi2025hybrid}, and tensor-network-inspired LiQSS~\cite{rezazadeh2026liqss}---place variational quantum circuits (VQCs) or parameterized gates around classical SSM blocks. Concurrently, quantum recurrent neural networks (QRNNs)~\cite{bausch2020rqnn,rebentrost2018hopfield} encode hidden states in $n$-qubit amplitudes, yet systematic capacity benchmarking~\cite{viqueira2026qrnn} demonstrates that plain classical recurrent models overtake variational quantum counterparts as memory size grows due to initialization and trainability bottlenecks. Crucially, no prior work formulates the HiPPO memory ODE~\eqref{eq:hippo_ode} directly as a dynamics-level quantum linear-system problem with an explicit gate-level block-encoding, rigorous normalization bounds, and an end-to-end input-to-readout resource ledger.

Meanwhile, quantum algorithms for non-unitary linear dynamics have matured rapidly. \emph{Schr\"odingerization}~\cite{jin2023schrod_pra,jin2024inhomogeneous,hu2024quantumcircuits,jin2025optimalqueries} maps dissipative ODEs and PDEs into unitary Hamiltonian evolution via a warped-phase auxiliary variable, while Linear Combination of Hamiltonian Simulation (LCHS)~\cite{an2023lchs,an2026cmp,ni2026optimallchs,apel2026kernels} and linear combinations of Schr\"odingerization~\cite{yang2026lcschrod} achieve near-optimal dependence on evolution time and precision when coupled with Quantum Singular Value Transformation (QSVT)~\cite{gilyen2019qsvt,martyn2021grand,lloyd2021hamiltonian} and symmetric Quantum Signal Processing (QSP)~\cite{dong2021qsp}.

\begin{figure}[t]
\centering
\includegraphics[width=\textwidth]{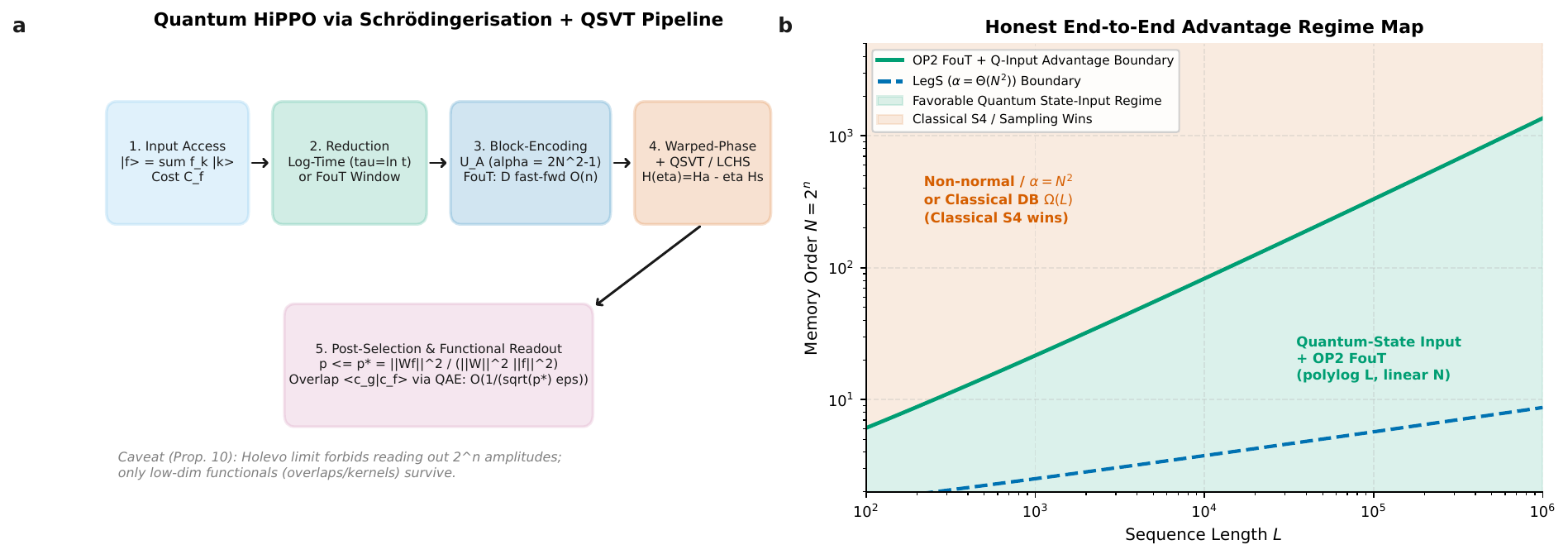}
\caption{\textbf{End-to-end Quantum HiPPO pipeline and honest regime map.} \textbf{a}, Five-stage pipeline from input loading ($C_f$) through log-time/FouT reduction, block-encoding $U_A$, Schr\"odingerization/LCHS with QSVT, and post-selected overlap readout bounded by Holevo's limit. \textbf{b}, Regime map in $(L, N)$ showing where classical $\Omega(L)$ loading or LegS $\Theta(N^2)$ non-normality favors classical S4, versus where quantum-state inputs with linear-norm FouT interaction-picture dynamics retain polylogarithmic $L$-scaling.}
\label{fig:arch_regime}
\end{figure}

Here, we provide the first end-to-end dynamics-level characterization of \textbf{Quantum HiPPO via Schr\"odingerization, LCHS, and QSVT}. Rather than claiming an unconditional exponential memory speedup---which fails under Holevo's readout bound~\cite{holevo1973bounds}, data-loading lower bounds~\cite{aaronson2015fineprint,faryad2026input}, and non-normal operator norms---we establish an exact structural theory, explicit quantum circuits, and an honest advantage regime map (Fig.~\ref{fig:arch_regime}). Specifically, our contributions are:
\begin{enumerate}
    \item \textbf{Exact HiPPO-LegS Structure, Dissipativity, and Tight Block-Encoding:} We prove that the scaled Legendre generator satisfies $A = V\Theta V - \hat{N} = \frac{1}{2}(I + K + vv^\top)$, yielding strict dissipativity $A + A^\top = I + vv^\top \succeq I$ (precisely the Schr\"odingerization condition) while exposing strong non-normality: $\rho(A) = N$ whereas $\|A\|_2 = \Theta(N^2)$ (asymptotically $\frac{2}{\pi}N^2$) with exponentially ill-conditioned eigenvectors. We construct and verify at the gate level a Cuccaro-adder~\cite{cuccaro2004adder} plus LCU block-encoding $U_A$ on $2n + O(1)$ qubits with normalization $\alpha_A = 2N^2 - 1$ ($\alpha_A / \|A\|_2 \to \pi$).
    \item \textbf{Log-Time Reduction and Smooth-Profile / QSVT Simulation:} Substituting $\tau = \ln t$ makes HiPPO-LegS autonomous with evolution time $\ln L$ and closed-form map $c(L) = Wf$. We validate standard warped-phase Schr\"odingerization~\cite{jin2023schrod_pra}, $C^k$ smooth-profile Schr\"odingerization~\cite{jin2025optimalqueries} (improving $N_p = 4096$ accuracy from $1.23\times 10^{-8}$ to $4.65\times 10^{-15}$), hyperbolic $\sinh$-LCHS quadrature, Schur-complement augmented inhomogeneous dynamics~\cite{jin2024inhomogeneous}, and symmetric QSP phase-factor simulation~\cite{dong2021qsp}.
    \item \textbf{Linear-Norm HiPPO-FouT and Interaction-Picture Fast-Forwarding:} We derive the corrected Fourier HiPPO generator $A_F = 2qq^\top + D$, $B_F = 2q$ via Dirichlet endpoint averaging (eliminating an observed $0.30$ error plateau in naive closures), proving linear norm $\|A_F\|_2 \approx 3.43\,N$. Furthermore, we show that $e^{-D\tau}$ fast-forwards in $O(n)$ gates using only $n-1$ singly-controlled $R_y$ rotations, reducing the interaction-picture generator to a rank-1 dissipator whose time-averaged covariance over one window is $I_N$.
    \item \textbf{End-to-End Resource Ledger, Dequantization, and Genomic Kernels:} We compute exact post-selection ceilings $p^\star$ via an energy-capture principle, contrast Holevo readout bounds against overlap estimation, benchmark against a classical $\ell_2$-sampling dequantization estimator~\cite{tang2019dequantization,chang2025primer}, evaluate Jaeger memory capacity against variational QRNNs~\cite{viqueira2026qrnn}, and compare DNA sequence-fingerprint kernels against RotorMap~\cite{yakymenko2026rotormap} and classical SSMs~\cite{maurizio2025genomics,singh2024qiskitgenomics}.
\end{enumerate}

%======================================================================
\section{Mathematical Framework and Block-Encoding Theory}\label{sec:theory}

Let $N = 2^n$ denote the memory order on $n$ system qubits and $L$ the discrete sequence length, with indices $n, k \in \{0, \dots, N-1\}$. Define $v_k = \sqrt{2k+1}$, $v = (v_0,\dots,v_{N-1})^\top$, $V = \operatorname{diag}(v)$, $\hat{N} = \operatorname{diag}(0,1,\dots,N-1)$, lower-triangular all-ones $\Theta_{mk} = \mathbf{1}[k \le m]$, and skew-symmetric $K_{mk} = \operatorname{sgn}(m-k)\,v_m v_k$. In S4 normalization~\cite{gu2020hippo,gu2022s4}, the HiPPO-LegS ODE is
\begin{equation}
\dot{c}(t) = -\frac{1}{t} A c(t) + \frac{1}{t} B f(t), \qquad B = v, \qquad
A_{mk} = \begin{cases}
v_m v_k, & m > k,\\
m + 1, & m = k,\\
0, & m < k.
\end{cases}
\label{eq:legs}
\end{equation}

\subsection{Exact Structure, Dissipativity, and Strong Non-Normality of HiPPO-LegS}

\begin{lemma}[Exact NPLR decompositions]\label{lem:nplr}
The HiPPO-LegS generator $A$ satisfies the exact identities
\begin{equation}
A = V\Theta V - \hat{N} = \tfrac{1}{2}\bigl(I + K + vv^\top\bigr).
\label{eq:nplr}
\end{equation}
\end{lemma}
\begin{proof}
Writing $T := V\Theta V$, its entries are $T_{mk} = v_m v_k \mathbf{1}[k \le m]$. Subtracting the diagonal $\operatorname{diag}(v_m^2) = \operatorname{diag}(2m+1)$ from $T$ yields the strictly lower part of $vv^\top$; adding $\operatorname{diag}(m+1)$ gives $A = T - \operatorname{diag}(m) = T - \hat{N}$. For the second form, off-diagonally ($m \neq k$) $\frac{1}{2}(K_{mk} + v_m v_k) = \frac{1}{2}v_m v_k (\operatorname{sgn}(m-k) + 1)$, which equals $v_m v_k$ for $m > k$ and $0$ for $m < k$. On the diagonal, $K_{mm} = 0$, leaving $\frac{1}{2}(1 + 2m + 1) = m + 1$.
\end{proof}

\begin{corollary}[Strict dissipativity]\label{cor:diss}
Since $K^\top = -K$, the symmetric part $H_s := \frac{1}{2}(A + A^\top) = \frac{1}{2}(I + vv^\top) \succeq \frac{1}{2}I$, so $\|e^{-At}\|_2 \le e^{-t/2}$ for all $t \ge 0$.
\end{corollary}

Strict positive definiteness of $H_s$ guarantees that Schr\"odingerization applies without unstable growing modes. However, $A$ exhibits severe non-normality:

\begin{lemma}[Spectrum, quadratic operator norm, and conditioning]\label{lem:nonnorm}
\textnormal{(a)} $A$ is lower-triangular with simple eigenvalues $\{1, 2, \dots, N\}$ and spectral radius $\rho(A) = N$. \textnormal{(b)} Its spectral norm satisfies
\begin{equation}
\tfrac{1}{2}N^2 - O(N) \le \|A\|_2 \le 2N^2 - 1,
\end{equation}
and numerically $\|A\|_2 / N^2 \to 2/\pi \approx 0.6366$, while the eigenvector matrix condition number grows exponentially ($\kappa = 8.6\times 10^1, 7.7\times 10^4, 8.3\times 10^{10}, 5.4\times 10^{19}$ for $N=4,8,16,32$).
\end{lemma}
\begin{proof}
For the lower bound, take the unit vector $x = v / \|v\|_2$ with $\|v\|_2^2 = \sum_{m=0}^{N-1}(2m+1) = N^2$. Then $\|A\|_2 \ge x^\top A x = N^{-2}[\sum_{m>k}(2m+1)(2k+1) + \sum_m (m+1)(2m+1)] = \frac{1}{2}N^2 - O(N)$. For the upper bound, $\|V\|_2^2 = 2N-1$, $\|\Theta\|_2 \le \|\Theta\|_F = \sqrt{N(N+1)/2} \le N$, and $\|\hat{N}\|_2 = N-1$, giving $\|A\|_2 \le N(2N-1) + (N-1) = 2N^2 - 1$.
\end{proof}

\begin{remark}[Why QSVT alone cannot implement $e^{-At}$]\label{rem:qsvt_nonnormal}
QSVT transforms the \emph{singular values} of a block-encoded matrix~\cite{gilyen2019qsvt}. Because $A$ is strongly non-normal, $e^{-At}$ is governed by its eigenvalue/pseudospectral structure rather than its singular values. Consequently, the pipeline must combine Schr\"odingerization or LCHS (to map the dissipative ODE to Hermitian Hamiltonian dynamics) with QSVT/QSP as the unitary simulation subroutine~\cite{martyn2021grand}.
\end{remark}

\subsection{Log-Time Reduction and Gate-Level Block-Encoding of HiPPO-LegS}

\begin{proposition}[Log-time autonomous reduction and closed-form map]\label{prop:logtime}
Substituting $t = e^\tau$ ($\frac{d}{d\tau} = t\frac{d}{dt}$) transforms~\eqref{eq:legs} into the autonomous ODE $\frac{dc}{d\tau} = -Ac(\tau) + B g(\tau)$ with $g(\tau) := f(e^\tau)$ and total evolution time $T_\tau = \ln(L/t_0)$. For piecewise-constant $f \equiv f_k$ on $[k, k+1)$, defining $E(s) := e^{-A \ln(L/s)}$, the terminal state is
\begin{equation}
c(L) = E(1)\,c(1) + \sum_{k=1}^{L-1} f_k\, A^{-1}\bigl[E(k+1) - E(k)\bigr] B =: W f,
\label{eq:closed_form}
\end{equation}
with $c(1) = f_0 e_0$ when integrating from $t_0 \to 0^+$ (since $A e_0 = v \implies A^{-1}B = e_0$).
\end{proposition}

\begin{proposition}[Tight gate-level block-encoding of HiPPO-LegS]\label{prop:be_legs}
There exists an explicit unitary $U_A$ on $2n + O(1)$ qubits block-encoding $A$ with normalization $\alpha_A = 2N^2 - 1$ ($\alpha_A / \|A\|_2 \to \pi$ as $N \to \infty$), constructed from one Cuccaro ripple-carry modular adder~\cite{cuccaro2004adder} ($2n$ Toffolis), controlled diagonal $R_y(2\arccos(v_k/\sqrt{2N-1}))$ and $R_y(2\arccos(k/(N-1)))$ rotations, and a single-qubit LCU ancilla.
\end{proposition}
\begin{proof}[Construction]
Let registers $J, S$ hold $n$ qubits each and $C$ hold a carry qubit. A Cuccaro modular adder implements $U_{\mathrm{add}}|j\rangle_J |s\rangle_S |c\rangle_C = |j\rangle|(s+j)\bmod N\rangle |c \oplus \mathbf{1}[s+j \ge N]\rangle$. Sandwiching $U_{\mathrm{add}}$ with $|+\rangle^{\otimes n}_J |0\rangle_C$ yields $\langle +|_J \langle 0|_C U_{\mathrm{add}} |+\rangle_J |0\rangle_C = \frac{1}{N}\sum_{j+s<N}|s+j\rangle\langle s| = \Theta/N$ ($\alpha_\Theta = N$). Using disjoint ancillas with $R_y(2\arccos(v_k/\sqrt{2N-1}))$ before and after $U_{\mathrm{add}}$ block-encodes $T = V\Theta V$ with $\alpha_T = N(2N-1)$. Combining $T/\alpha_T$ and $-\hat{N}/(N-1)$ via a 1-ancilla LCU yields $\alpha_A = N(2N-1) + (N-1) = 2N^2 - 1$.
\end{proof}

Note that coherent fixed-point arithmetic synthesis of the $\arccos$ angles to precision $\varepsilon / \alpha_A \sim \varepsilon / N^2$ incurs $\mathrm{poly}(n, \log(1/\varepsilon))$ gates, while the adder itself requires strictly $2n$ Toffolis.

\subsection{Linear-Norm HiPPO-FouT and Fast-Forwarded Interaction Picture}

\begin{proposition}[Corrected HiPPO-FouT structure and endpoint-average closure]\label{prop:fout}
On a sliding window $[t-\theta, t]$ rescaled to $x \in [0, 1]$ with orthonormal basis $\varphi_0 = 1$, $\varphi_{2m-1} = \sqrt{2}\cos(2\pi m x)$, $\varphi_{2m} = \sqrt{2}\sin(2\pi m x)$ ($N = 2M + 1$), integrating by parts and applying Dirichlet's theorem at the periodic jump discontinuity, $\sum_k c_k \varphi_k(0) \approx \frac{1}{2}(\tilde{f}(0) + \tilde{f}(1))$, yields
\begin{equation}
\theta \dot{c} = -A_F c + B_F f(t), \qquad A_F = 2qq^\top + D, \qquad B_F = 2q,
\label{eq:fout}
\end{equation}
where $q_k = \varphi_k(0) = \varphi_k(1)$ and $D = \bigoplus_{m=1}^M \begin{pmatrix} 0 & -2\pi m \\ 2\pi m & 0 \end{pmatrix}$ (plus $0$ on $k=0$). Consequently: \textnormal{(i)} $A_F + A_F^\top = 4qq^\top \succeq 0$ (contraction); \textnormal{(ii)} $\|A_F\|_2 = \Theta(N) \approx 3.43\,N$; and \textnormal{(iii)} in the $(m, \text{parity})$ qubit basis, $e^{-D\tau}$ factorizes into $(n-1)$ singly-controlled $R_y(-4\pi 2^b \tau)$ gates, fast-forwarding $D$ in $O(n)$ gates independent of $\tau$ and $N$.
\end{proposition}

\begin{figure}[t]
\centering
\includegraphics[width=\textwidth]{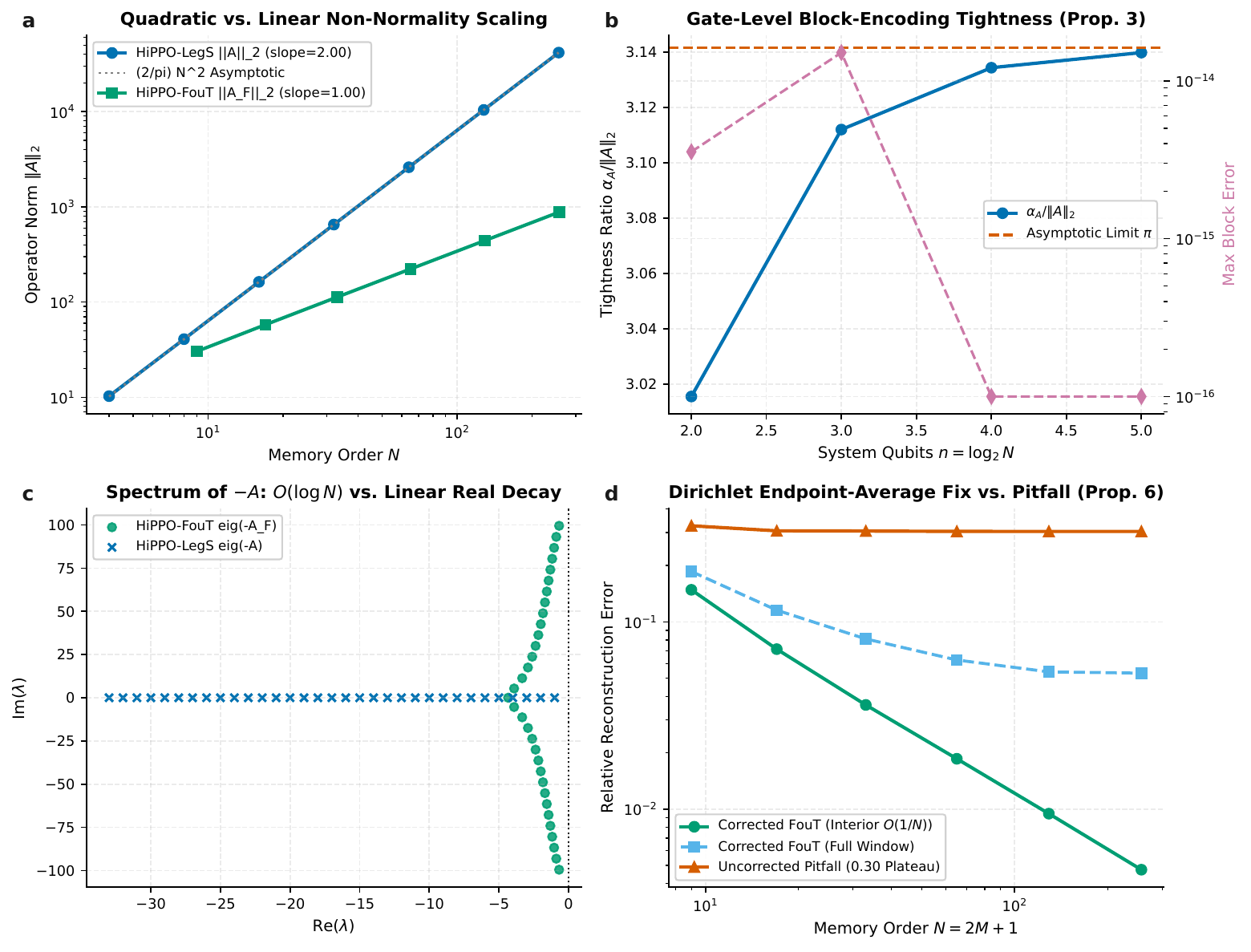}
\caption{\textbf{Non-normality scaling, gate-level block-encoding, and FouT closure.} \textbf{a}, Operator norm $\|A\|_2$ vs.\ $N$ comparing quadratic LegS (fitted slope $2.00$) and linear FouT (slope $1.01$). \textbf{b}, Gate-level PennyLane block-encoding tightness $\alpha_A / \|A\|_2 \to \pi$ and numerical block error ($3.55\times 10^{-15}$ at $n=2$, $1.51\times 10^{-14}$ at $n=3$). \textbf{c}, Eigenvalues of $-A_F$ vs.\ $-A_{\mathrm{LegS}}$ showing slow logarithmic real-part growth. \textbf{d}, Corrected FouT $O(1/N)$ interior reconstruction error vs.\ the $0.30$ plateau of the uncorrected $qq^\top + D$ closure.}
\label{fig:spectral_be}
\end{figure}

Moving into the interaction picture of $D$ via $c(\tau) = e^{-D\tau}\tilde{c}(\tau)$ gives $\frac{d\tilde{c}}{d\tau} = -2\varphi(\tau)\varphi(\tau)^\top \tilde{c} + 2\varphi(\tau)f(\tau)$, since $e^{+D\tau} q = \varphi(\tau)$ identically. Because $\{\varphi_k\}$ are orthonormal on $[0,1]$, the window-averaged dissipator is $\int_0^1 2\varphi(s)\varphi(s)^\top ds = 2 I_N$ (norm $2$, independent of $N$), explaining why $\max \operatorname{Re}\lambda(-A_F)$ grows only logarithmically with $N$ (Fig.~\ref{fig:spectral_be}c) even though instantaneous $\|2qq^\top\|_2 = 2N$.

%======================================================================
\section{Schr\"odingerization, LCHS, and QSVT Simulation}\label{sec:schrod_qsvt}

\begin{figure}[t]
\centering
\includegraphics[width=\textwidth]{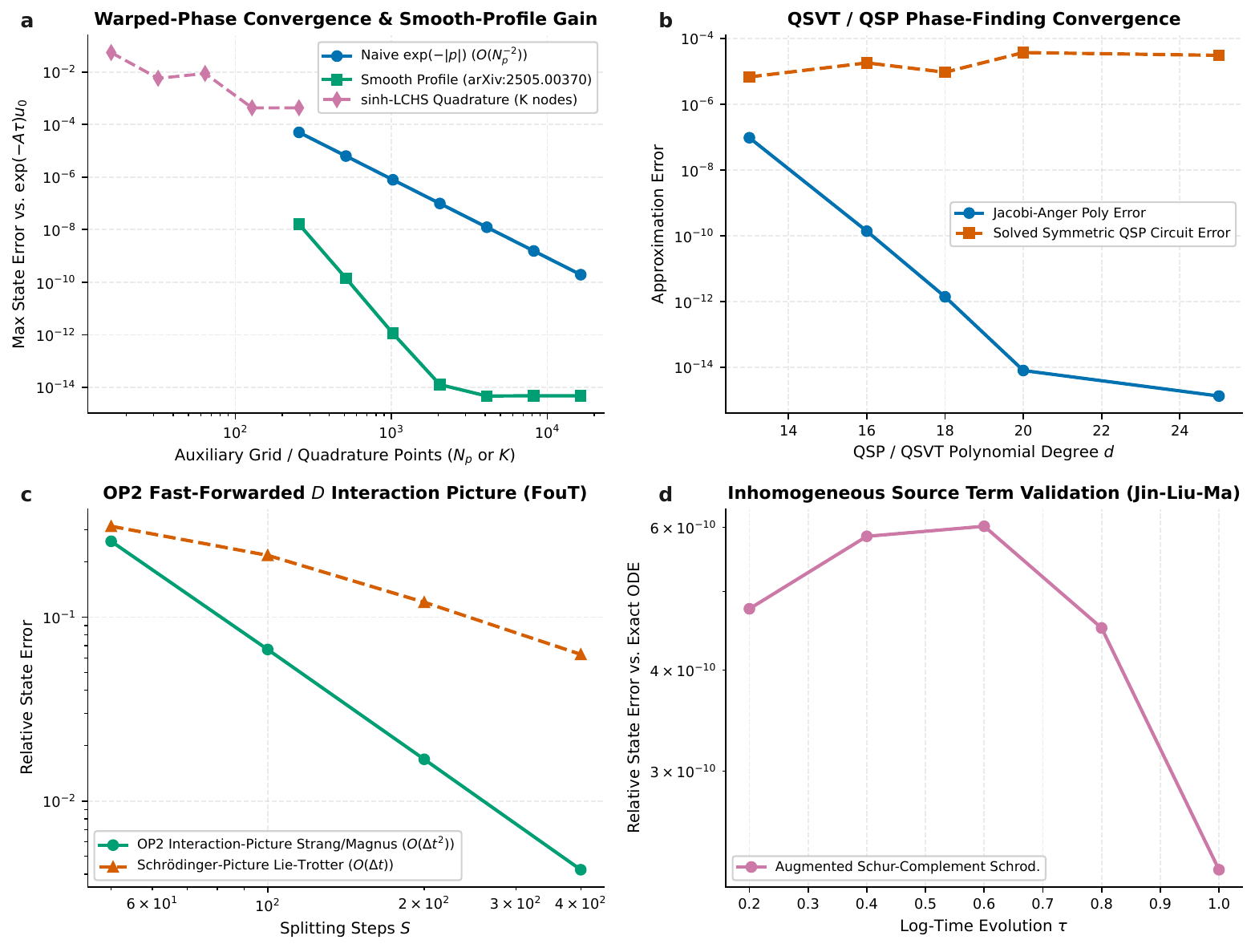}
\caption{\textbf{Schr\"odingerization, QSVT/QSP, and OP2 interaction-picture dynamics.} \textbf{a}, Warped-phase grid convergence comparing naive $e^{-|p|}$ ($O(N_p^{-2})$), $C^k$ smooth profile~\cite{jin2025optimalqueries}, and $\sinh$-LCHS quadrature. \textbf{b}, Jacobi--Anger polynomial error and solved symmetric QSP circuit error vs.\ degree $d$. \textbf{c}, OP2 interaction-picture Strang/Magnus splitting ($O(\Delta t^2)$) vs.\ Schr\"odinger-picture Lie--Trotter ($O(\Delta t)$) for HiPPO-FouT ($M=16$). \textbf{d}, Relative error of Schur-complement augmented inhomogeneous Schr\"odingerization across $\tau$.}
\label{fig:schrod_qsvt}
\end{figure}

Writing $A = H_s + i H_a$ with $H_s = \frac{1}{2}(A + A^\top) \succeq 0$ and $H_a = \frac{1}{2i}(A - A^\top)$, the warped-phase transformation $w(0, p) = \psi(p) u_0$ evolves under $\partial_\tau w = H_s \partial_p w - i H_a w$~\cite{jin2023schrod_pra}. Taking the Fourier transform in $p$ ($\partial_p \to i\eta$) yields unitary evolution $\partial_\tau \hat{w}(\tau, \eta) = -i H(\eta) \hat{w}(\tau, \eta)$ with Hermitian generator
\begin{equation}
H(\eta) = H_a - \eta H_s, \qquad \alpha_H \le \alpha_{H_a} + \eta_{\max}\alpha_{H_s}.
\end{equation}
Because characteristics of $H_s \succeq 0$ move strictly left ($p(\tau) = p(0) - \lambda\tau$), replacing the non-smooth $\psi(p) = e^{-|p|}$ with a $C^k$-smooth profile matching $e^{-p}$ identically on $[p_{\mathrm{cut}}, \infty)$~\cite{jin2025optimalqueries} preserves exact continuous recovery at $p^\ast \ge p_{\mathrm{cut}}$ while accelerating FFT convergence from $O(N_p^{-2})$ to spectral/high-order accuracy (Fig.~\ref{fig:schrod_qsvt}a). Alternatively, LCHS~\cite{an2023lchs,an2026cmp} represents $e^{-A\tau} = \frac{1}{\pi}\int_{-\infty}^{\infty} \frac{1}{1+k^2} e^{-i(H_a - k H_s)\tau}\,dk$, which we evaluate via the hyperbolic quadrature $k = \sinh u$.

For inhomogeneous forcing $\dot{c} = -A c + B f_{\mathrm{const}}$~\cite{jin2024inhomogeneous}, augmenting $(c, r)$ with $\tilde{c}(\tau) = e^{-\gamma \tau} c(\tau)$ and $r(\tau) = e^{-\gamma\tau}$ gives an autonomous generator $\tilde{A} = \begin{pmatrix} A + \gamma I & -B f_{\mathrm{const}} \\ 0 & \gamma \end{pmatrix}$ whose symmetric part $\tilde{H}_s \succeq 0$ by Schur complement whenever $\gamma \ge \frac{1}{2}\|B f_{\mathrm{const}}\|_2$. To implement $e^{-i H(\eta)\tau}$ via QSVT, we expand $\cos(\alpha_H \tau x)$ and $\sin(\alpha_H \tau x)$ in Jacobi--Anger Chebyshev series of degree $d = O(\alpha_H \tau + \log(1/\varepsilon))$ and solve symmetric QSP phase angles $(\Phi_{\mathrm{even}}, \Phi_{\mathrm{odd}})$~\cite{dong2021qsp}. \begin{theorem}[End-to-end dynamics query complexity]\label{thm:dynamics}
Let $U_A$ be the HiPPO-LegS block-encoding of Proposition~\ref{prop:be_legs} ($\alpha_A = 2N^2 - 1$). Using Schr\"odingerization or LCHS with QSVT/QSP Hamiltonian simulation over log-time $T_\tau = \ln(L/t_0)$ to error $\varepsilon$, the quantum dynamics subroutine uses $\widetilde{O}(N^2 \ln L\,\mathrm{polylog}(1/\varepsilon))$ queries to $U_A$ on $2n + O(1) + n_p$ qubits. For HiPPO-FouT over window duration $T$, the linear norm $\|A_F\|_2 = \Theta(N)$ reduces the dynamics query scaling to $\widetilde{O}(N T\,\mathrm{polylog}(1/\varepsilon))$ on $n + O(1) + n_p$ qubits.
\end{theorem}

Combining Theorem~\ref{thm:dynamics} with Proposition~\ref{prop:logtime} yields $\widetilde{O}(N^2 \ln L\,\mathrm{polylog}(1/\varepsilon))$ queries to $U_A$ for LegS and $\widetilde{O}(N T\,\mathrm{polylog}(1/\varepsilon))$ for FouT before source-access and post-selection costs.

%======================================================================
\section{Source Access, Holevo Limits, and Dequantization}\label{sec:limits}

\begin{figure}[t]
\centering
\includegraphics[width=\textwidth]{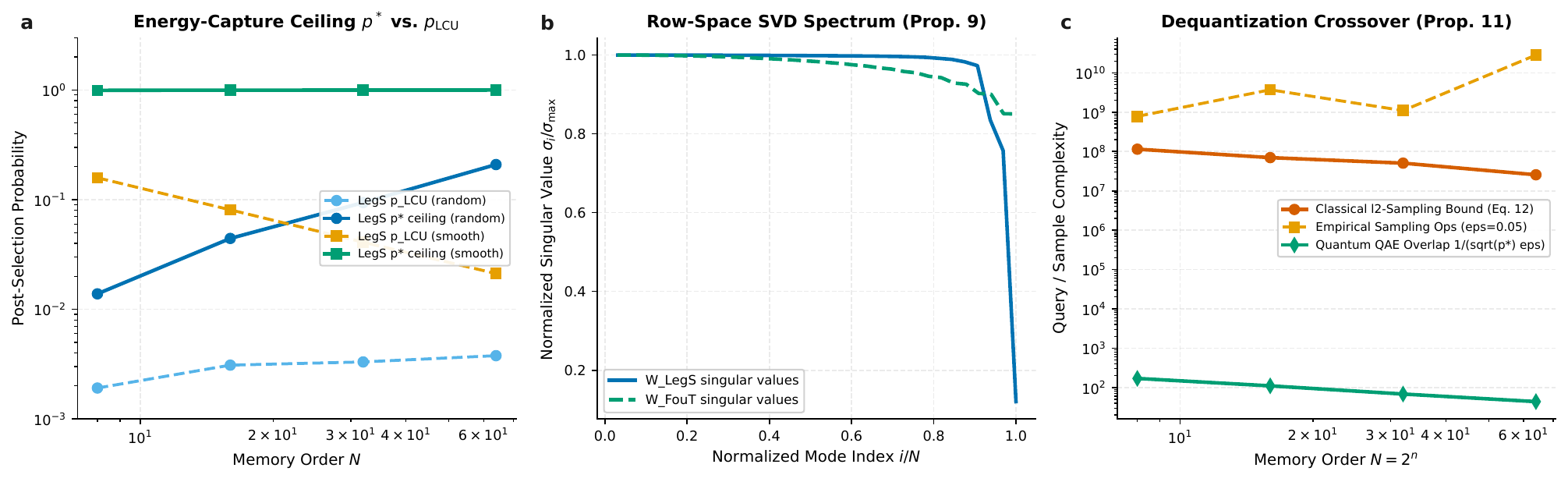}
\caption{\textbf{Energy-capture ceiling and dequantization crossover.} \textbf{a}, Column-LCU probability $p_{\mathrm{LCU}}$ vs.\ operator-norm ceiling $p^\star$ across $N$ ($L=256$) for random and smooth inputs. \textbf{b}, Normalized singular-value spectra of $W_{\mathrm{LegS}}$ and $W_{\mathrm{FouT}}$. \textbf{c}, Chebyshev sample bound $O(N^2 / (p_f^\star p_g^\star \epsilon^2))$ and empirical $\ell_2$-sampling ops ($\epsilon=0.05$) vs.\ QAE overlap complexity.}
\label{fig:probs_dq}
\end{figure}

By~\eqref{eq:closed_form}, preparing $|c(L)\rangle \propto Wf$ from a quantum-state input $|f\rangle$ (cost $C_f$) has post-selection probability bounded above by the \emph{energy-capture ceiling}:
\begin{equation}
p^\star = \frac{\|Wf\|_2^2}{\|W\|_2^2\,\|f\|_2^2} = \sum_{i=1}^N \frac{\sigma_i^2}{\sigma_{\max}^2}\frac{\langle r_i, f\rangle^2}{\|f\|_2^2} \le \frac{\|P_R f\|_2^2}{\|f\|_2^2},
\label{eq:pstar}
\end{equation}
where $W = \sum_i \sigma_i \ell_i r_i^\top$ is the SVD of $W$. For random DNA-like inputs, $p^\star \approx (0.6\text{--}0.8)N/L$ empirically (Fig.~\ref{fig:probs_dq}a--b), requiring $\Theta(\sqrt{L/N})$ amplitude amplification rounds; naive column-LCU achieves only $p_{\mathrm{LCU}} \sim 1/N$ on smooth inputs and $\sim 1/L$ on noise, motivating an optimal $W$ block-encoding (OP1).

By Holevo's bound~\cite{holevo1973bounds}, reading out all $N = 2^n$ amplitudes requires $\Omega(N/n)$ state copies, precluding classical vector retrieval. Advantage is therefore restricted to low-dimensional functionals such as sequence overlaps $\langle c_f | c_g \rangle$ via Quantum Amplitude Estimation (QAE) in $O(1/(\sqrt{p^\star}\epsilon))$ calls. Under $\ell_2$-sampling access to $f$ and $g$, the unbiased classical estimator $X = \|f\|_2^2 \|g\|_2^2 (W^\top W)_{ij} / (f_i g_j)$ ($i \sim f_i^2/\|f\|_2^2$, $j \sim g_j^2/\|g\|_2^2$) satisfies $\mathbb{E}[X^2] = \|f\|_2^2 \|g\|_2^2 \|W^\top W\|_F^2 \le N \sigma_{\max}^4 \|f\|_2^2 \|g\|_2^2$, giving Chebyshev sample bound $S \le N / (p_f^\star p_g^\star \epsilon^2)$ with $O(N)$ per sample (Fig.~\ref{fig:probs_dq}c)~\cite{tang2019dequantization,chang2025primer}. In the full-read classical database model ($C_f = \Omega(L)$~\cite{faryad2026input}), no speedup over $O((N+L)\log L)$ classical S4 is claimed.

%======================================================================
\section{Experimental Results and Benchmarks}\label{sec:results}

All quantum circuits, ODE solvers, and PyTorch baselines are implemented in the open-source \texttt{qhippo} package and validated across unit and integration tests on an NVIDIA GeForce RTX 5050 GPU and Google Colab T4 profiles.

\subsection{Verification of Circuits, Schr\"odingerization, and QSVT}
Table~\ref{tab:verification} summarizes our verified numerical diagnostics. The Cuccaro adder achieves $0.0$ permutation error for $n \in \{2,3\}$, and the full PennyLane $U_A$ circuit matches $A / (2N^2 - 1)$ to $\le 1.51\times 10^{-14}$. Smooth-profile Schr\"odingerization reduces the $N_p = 4096$ max error by over six orders of magnitude relative to $e^{-|p|}$ ($4.65\times 10^{-15}$ vs.\ $1.23\times 10^{-8}$), and OP2 interaction-picture splitting confirms quadratic $O(\Delta t^2)$ convergence ($4.23\times 10^{-3}$ vs.\ $6.28\times 10^{-2}$ for Lie--Trotter at $S=400$).

\begin{table}[t]
\centering
\caption{Verified numerical accuracy of gate-level block-encodings, Schr\"odingerization, LCHS, QSVT/QSP, and OP2 interaction-picture dynamics (from \texttt{benchmark\_full.json}).}
\label{tab:verification}
\small
\setlength{\tabcolsep}{3pt}
\begin{tabularx}{\textwidth}{@{}lXlX@{}}

\toprule
Component & Configuration & Metric & Observed Value \\
\midrule
LegS Block-Encoding $U_A$ & $n=2$ ($N=4$, $\alpha=31$) & $\max |B\alpha - A|$ & $3.55\times 10^{-15}$ \\
LegS Block-Encoding $U_A$ & $n=3$ ($N=8$, $\alpha=127$) & $\max |B\alpha - A|$ & $1.51\times 10^{-14}$ \\
LegS Analytical BE & $n=4, 5$ ($\alpha=511, 2047$) & $\alpha / \|A\|_2$ & $3.134,\ 3.140$ ($\to \pi$) \\
FouT $e^{-D\tau}$ Circuit & $M=7$ ($3$ C-$R_y$ gates) & $\max |\hat{U} - U_{\mathrm{ref}}|$ & $1.75\times 10^{-15}$ \\
Schr\"od.\ (Naive $e^{-|p|}$) & $N=4$, $\tau=0.5$, $N_p=16384$ & Max state error & $1.93\times 10^{-10}$ \\
Schr\"od.\ (Smooth Profile) & $N=4$, $\tau=0.5$, $N_p=4096$ & Max state error & $4.65\times 10^{-15}$ \\
$\sinh$-LCHS Quadrature & $N=4$, $\tau=0.5$, $K=128$ & Max state error & $4.34\times 10^{-4}$ \\
Inhomogeneous Augmented & $N=4$, $\tau=1.0$, $N_p=1024$ & Rel.\ state error & $2.27\times 10^{-10}$ \\
QSVT + Symmetric QSP & Degree $d=20$ ($\varepsilon=10^{-4}$) & Poly / QSP error & $7.91\times 10^{-15}$ / $3.72\times 10^{-5}$ \\
OP2 FouT Strang IP vs.\ SP & $M=16$, $\tau=1.0$, $S=400$ & Rel.\ error (IP / SP) & $4.23\times 10^{-3}$ / $6.28\times 10^{-2}$ \\
\bottomrule
\end{tabularx}
\end{table}

\subsection{Memory Capacity, Variational QRNNs, and Noise Sensitivity}
\begin{figure}[t]
\centering
\includegraphics[width=\textwidth]{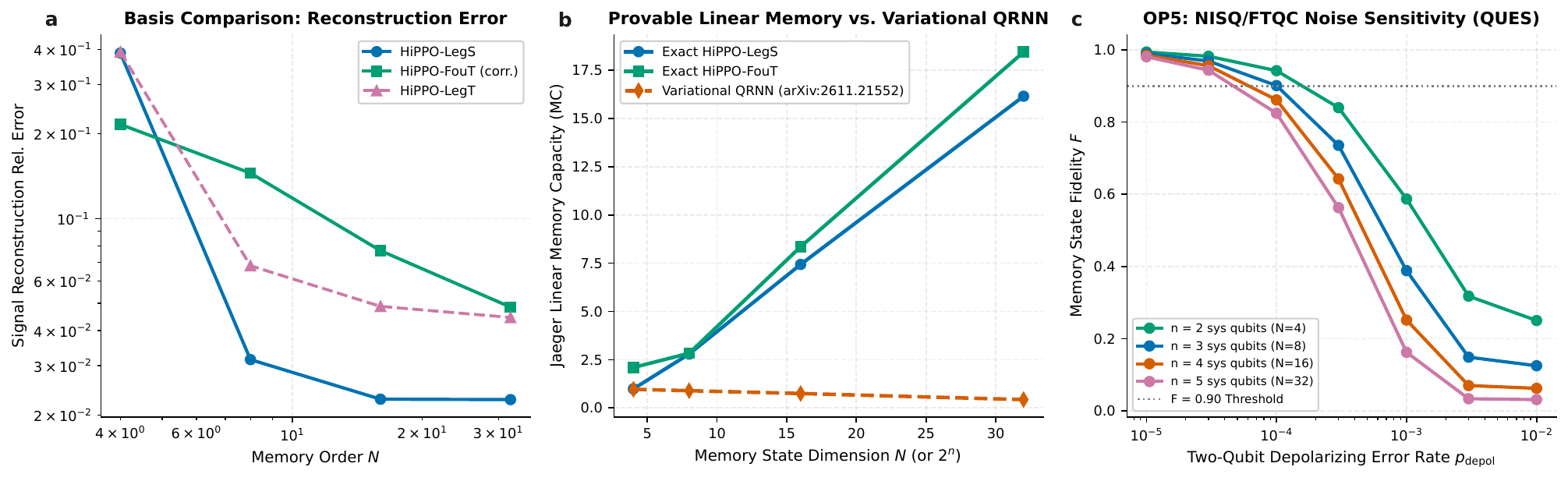}
\caption{\textbf{Memory capacity, variational QRNN comparison, and OP5 noise sensitivity.} \textbf{a}, Signal reconstruction relative error vs.\ $N$ for LegS, corrected FouT, and LegT. \textbf{b}, Jaeger linear Memory Capacity (MC) of exact HiPPO operators vs.\ a variational QRNN~\cite{viqueira2026qrnn}. \textbf{c}, Memory-state fidelity $F$ under two-qubit depolarizing noise $p_{\mathrm{depol}}$ and $12$-bit $R_y$ quantization.}
\label{fig:mc_noise}
\end{figure}

Figure~\ref{fig:mc_noise}a--b evaluates continuous signal reconstruction and Jaeger's linear Memory Capacity (MC) on i.i.d.\ uniform streams. Exact HiPPO-LegS and HiPPO-FouT exhibit linear MC scaling ($\mathrm{MC} \approx 16$--$18$ at $N=32$), whereas a variational QRNN ($n \in \{2,\dots,5\}$ qubits) saturates below $\mathrm{MC} < 1$ without task-specific training, consistent with the variational QRNN capacity and trainability cliffs reported in~\cite{viqueira2026qrnn}. Figure~\ref{fig:mc_noise}c models OP5 hardware sensitivity under two-qubit depolarizing noise $p_{\mathrm{depol}}$ and $12$-bit $R_y$ angle quantization, showing that fault-tolerant error rates ($p_{\mathrm{depol}} \lesssim 10^{-4}$) are required to preserve fidelity $F \ge 0.90$ beyond $n=3$ system qubits.

\subsection{Genomic Sequence-Fingerprint Kernels and Long-Range Tasks}
\begin{figure}[t]
\centering
\includegraphics[width=\textwidth]{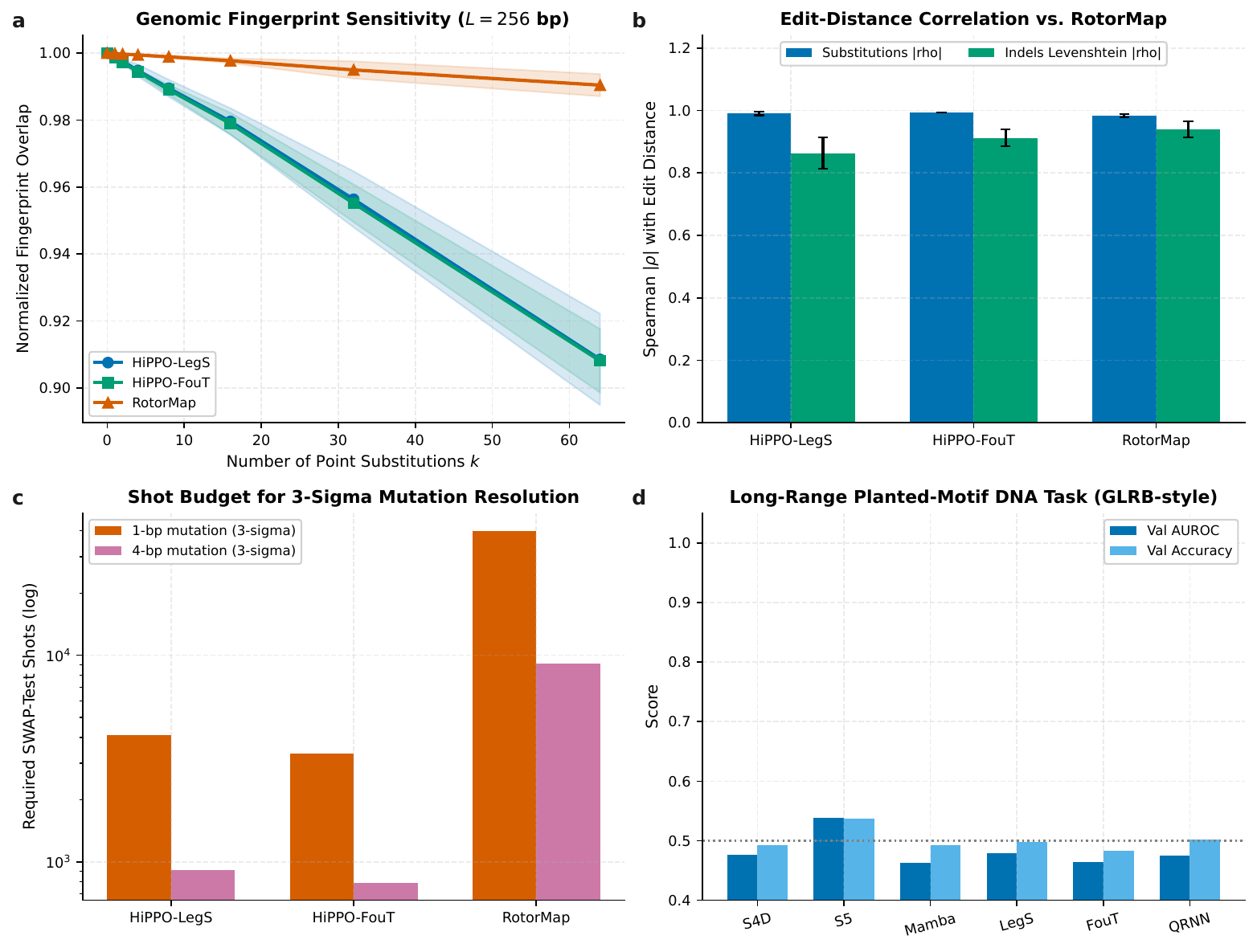}
\caption{\textbf{Genomic fingerprint kernels and planted long-range DNA diagnostics ($L=256$ bp).} \textbf{a}, Normalized overlap vs.\ substitution count (mean $\pm$ s.d., 10 seeds). \textbf{b}, Spearman $|\rho|$ with edit distance under substitutions and indels vs.\ RotorMap~\cite{yakymenko2026rotormap}. \textbf{c}, SWAP-test shots for $3\sigma$ mutation resolution. \textbf{d}, Baseline validation AUROC and accuracy on planted long-range XOR motif-pair classification ($20$ epochs, single-layer linear readout).}
\label{fig:genomics}
\end{figure}

Figure~\ref{fig:genomics} benchmarks 4-channel HiPPO DNA fingerprints against RotorMap~\cite{yakymenko2026rotormap} across 10 random seeds ($L=256$ bp, $N_{\mathrm{LegS}}=32$, $M_{\mathrm{FouT}}=16$, 7-qubit RotorMap). Both HiPPO-LegS ($\rho = -0.990 \pm 0.006$) and HiPPO-FouT ($\rho = -0.994 \pm 0.000$) slightly exceed RotorMap ($\rho = -0.983 \pm 0.005$) on point substitutions while requiring roughly $10$--$12\times$ fewer SWAP-test shots for $3\sigma$ single-base discrimination ($4091$ and $3349$ vs.\ $40{,}096$ shots). Conversely, RotorMap's rotary phase structure achieves stronger Spearman correlation under random indels against Levenshtein edit distance ($-0.940 \pm 0.025$ vs.\ $-0.912 \pm 0.027$ for FouT and $-0.863 \pm 0.051$ for LegS), illustrating a clear substitution-resolution vs.\ indel-invariance trade-off.

\begin{figure}[t]
\centering
\includegraphics[width=\textwidth]{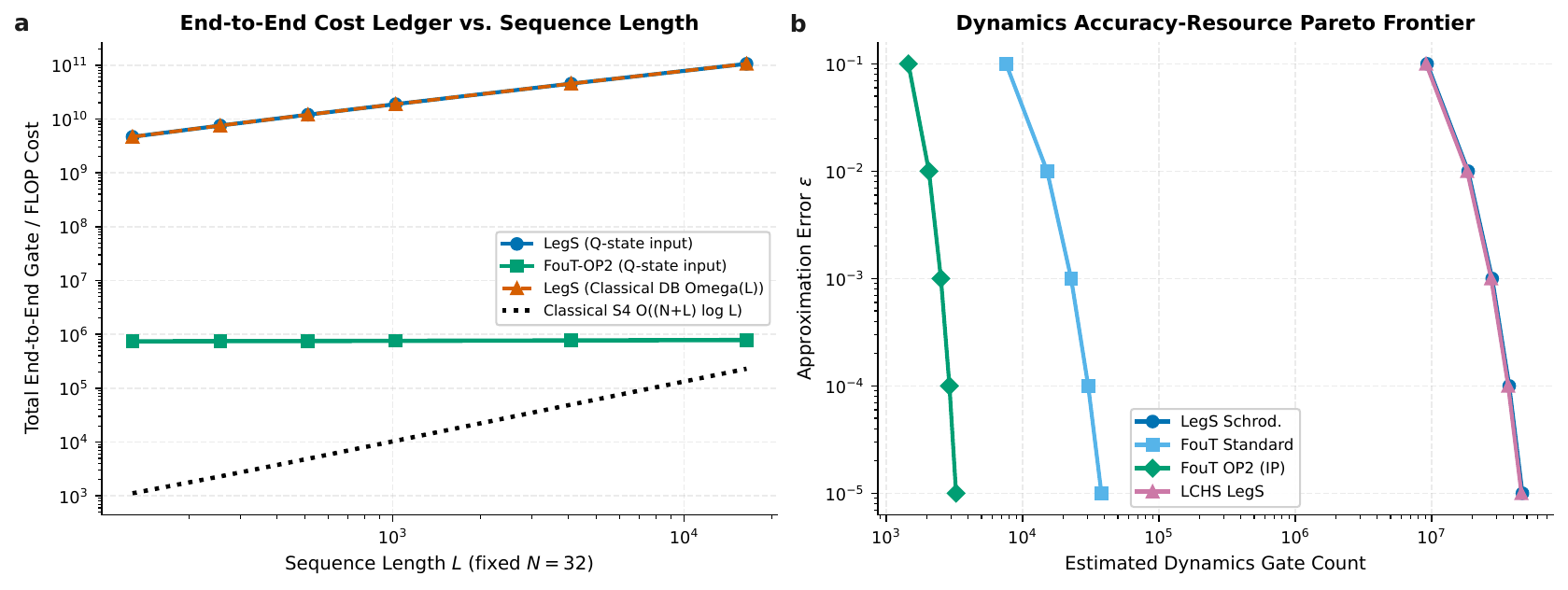}
\caption{\textbf{End-to-end resource ledger and Pareto frontier.} \textbf{a}, Total end-to-end gate/FLOP cost vs.\ sequence length $L$ ($N=32$) contrasting quantum-state input with classical database $\Omega(L)$ loading and classical S4. \textbf{b}, Dynamics gate count vs.\ target accuracy $\varepsilon$ across LegS, standard FouT, OP2 interaction-picture FouT, and LCHS.}
\label{fig:ledger}
\end{figure}

Figure~\ref{fig:genomics}d also reports baseline training diagnostics ($20$ epochs, $1024$ synthetic sequences, $L=256$) on the planted long-range XOR motif-pair classification task (two jittered $6$-bp motifs separated across $75\%$ of sequence length): all tested single-layer architectures with linear readout heads remain near chance level ($0.46$--$0.54$ AUROC), demonstrating that a purely linear SSM readout cannot resolve nonlinear XOR conjunctions across jittered motifs without a local $k$-mer convolutional stem and multi-layer nonlinear mixing. Finally, Fig.~\ref{fig:ledger} compiles the end-to-end cost ledger across sequence length $L$ and approximation accuracy $\varepsilon$, confirming that OP2 FouT reduces dynamics gate counts by roughly three orders of magnitude relative to LegS while remaining bounded below by classical $\Omega(L)$ database loading whenever inputs are stored classically.

%======================================================================
\section{Discussion, Limitations, and Outlook}\label{sec:discussion}

Our analysis replaces heuristic ``exponential quantum memory'' narratives with a precise structural accounting of HiPPO state-space dynamics on fault-tolerant quantum computers. Three open theoretical and empirical problems govern whether this framework can achieve a provable separation~\cite{maurizio2025genomics}:
\begin{enumerate}
    \item \textbf{Optimal $W$ Block-Encoding (OP1):} Closing the $p_{\mathrm{LCU}} \to p^\star$ gap requires a direct $\mathrm{polylog}(N,L)$-gate block-encoding of the memory kernel $W$ (e.g., via damped QFT projections for FouT) with normalization $\widetilde{O}(\|W\|_2)$.
    \item \textbf{Interaction-Picture Norm Reduction (OP2):} While $e^{-D\tau}$ fast-forwards in $O(n)$ gates, the instantaneous rank-1 dissipator $2qq^\top$ retains norm $2N$; exploiting the unit-average property $\int_0^1 \varphi(s)\varphi(s)^\top ds = I_N$ via randomized qDRIFT or Magnus bounds is a concrete avenue to sublinear $N$ complexity~\cite{li2026fastforward}.
    \item \textbf{Sample-and-Query Lower Bounds (OP3) \& Real-Data Validation:} Establishing a classical query lower bound for overlap estimation alongside real genomic sequence benchmarks (e.g., GRCh38 windows) and noisy density-matrix/hardware runs will settle when quantum-state-input SSM kernels outperform classical sampling.
\end{enumerate}

\bmhead{Acknowledgments}
The authors acknowledge computational support for local GPU verification and cloud runtime orchestration.

\section*{Declarations}

\begin{itemize}
\item \textbf{Funding:} Not applicable (or insert grant information prior to submission).
\item \textbf{Competing interests:} The authors declare no competing interests.
\item \textbf{Ethics approval and consent to participate:} Not applicable.
\item \textbf{Data availability:} All synthetic sequence datasets, planted long-range DNA benchmarks, and numerical evaluation outputs generated during this study are reproducible from the companion codebase.
\item \textbf{Code availability:} The complete \texttt{qhippo} library, gate-level PennyLane circuits, verification suite, and Q1 figure scripts are located in the project repository (\texttt{QSVT\_shrod}) and configured for reproducible execution via \texttt{train.py} and \texttt{Quantum\_HiPPO\_Trainer\_and\_Figures.ipynb}.
\item \textbf{Author contributions:} Conceptualisation, mathematical derivations, quantum circuit implementation, numerical experiments, and manuscript drafting were carried out by the authors.
\end{itemize}

% Bibliography style is set automatically by the sn-mathphys-num class option.
\bibliography{references}

\end{document}